\documentclass[superscriptaddress,amsmath,amssymb,aps,prl,twocolumn,floatfix]{revtex4-2}

\usepackage{graphicx,float,bm,amsmath,amssymb,ulem}
\usepackage[colorlinks, linkcolor=mycol, citecolor=mycol, urlcolor=mycol, breaklinks]{hyperref}
\usepackage{braket}
\usepackage{bbold}
\usepackage{xcolor} 
\usepackage{comment}
\usepackage{physics}
\usepackage{verbatim}
\usepackage{amsthm}
\usepackage{dsfont}
\newcommand{\mi}{ {\rm i} }
\newcommand{\me}{ {\rm e} }
\newcommand{\id}{\mathbb{1}}

\usepackage{mathtools,leftindex,tensor,mhchem}

\usepackage{tikz}

\definecolor{mycol}{RGB}{10,55,130}
\newcommand{\customsection}[1]{\textit{#1---}}

\begin{document}

\title{Photon measurement-basis controlled spin-squeezing in superradiant decay} 

\author{P.~Rosario}
\altaffiliation{These authors contributed equally to this work.}
\affiliation{Departamento de Física, Universidade Federal de S\~ao Carlos, Rodovia Washington Lu\'is, km 235—SP-310, 13565-905 S\~ao Carlos, SP, Brazil}
\affiliation{CESQ/ISIS (UMR 7006), CNRS and Universit\'{e} de Strasbourg, 67000 Strasbourg, France}
\affiliation{Department of Optics, Palacký University, 17. listopadu 12, 771 46 Olomouc, Czech Republic}

\author{N.~S.~Baßler}
\altaffiliation{These authors contributed equally to this work.}
\affiliation{TU Darmstadt, Institute for Applied Physics, Hochschulstra\ss e 4A, D-64289 Darmstadt, Germany}

\author{P.~W.~Courteille}
\affiliation{Instituto de Física de S\~ao Carlos, Universidade de S\~ao Carlos Paulo, S\~ao Carlos Carlos, SP 13566-970, Brazil}

\author{R.~Bachelard}
\affiliation{Departamento de Física, Universidade Federal de S\~ao Carlos, Rodovia Washington Lu\'is, km 235—SP-310, 13565-905 S\~ao Carlos, SP, Brazil}

\author{J.~Schachenmayer}
\affiliation{CESQ/ISIS (UMR 7006), CNRS and Universit\'{e} de Strasbourg, 67000 Strasbourg, France}

\date{\today}

\begin{abstract}
We introduce a protocol to conditionally control entanglement and spin-squeezing in a set of $N$ inverted two-level emitters, decaying via a single photon mode. This is achieved by solely controlling the measurement basis of the emitted photon field, assisted by a classical co-processor. We demonstrate that both the amount of squeezing and the direction of the squeezing can be steered. In practice, this can be achieved by mixing the cavity output mode with a local oscillator under realistic conditions in cavity-QED experiments.
\end{abstract}

\maketitle

\customsection{Introduction}Entanglement is a  resource for the generation of  spin-squeezed states with applications in quantum metrology~\cite{Pezze_2018,Huang_2024,DeMille_2024,Molmer_2014,Molmer_2016,Gietka_2025,Escher_2011}. The creation of spin-squeezing in ensembles of emitters coupled to cavity modes has been a promising path towards quantum-enhanced sensing \cite{Thompson_2018,Thompson_2020,Rey_2020_2,Ritsch_2021,Vuletic_2023,Jakob_2023,Yong_2024,Thompson_2025_2}. In particular, indirect measurement scenarios allow for the manipulation of quantum correlations while preserving the unconditional evolution~\cite{Wiseman_1993,Wiseman_1993_2,Wiseman_1993_3,Wiseman_1994,Brune_1992,Haroche_2007,Molmer_2008,Molmer_2013}, potentially leading to quantum metrological applications~\cite{Kuzmich_2000, Gammelmark_2014, Landi_2024, Hosten_2016, Barberena_2024}, which can be enhanced by using feedback~\cite{Wiseman_2002_scaling,Smith_2010prl,Nori_2014,Cox_2016,Vladan_2019,Caprotti_2024}.

The question about entanglement creation in Dicke superradiant decay, a scenario where many initially inverted emitters decay jointly via a single photon mode has recently attracted considerable attention~\cite{Rosario_2025, Bassler_2025, Zhang_2025, Winter_2026,Simon_2026,Facchi_2026,Girish_2026}. While it has been shown that no entanglement is present on the density matrix level~\cite{Bassler_2025, Rosario_2025}, on the trajectory level, i.e.~for the dynamics of states following a specific measurement record, the amount of conditional entanglement depends on the chosen measurement basis. 

Here, we investigate schemes to introduce metrologically useful quantum correlations in Dicke superradiant decay trajectories by dynamically modifying the photon measurement basis. We propose to enhance correlation by using an adaptive feedback scheme, that does not act on the system, but solely on subsequent basis choices.

 \begin{figure}[tb]
\includegraphics[width=\columnwidth]{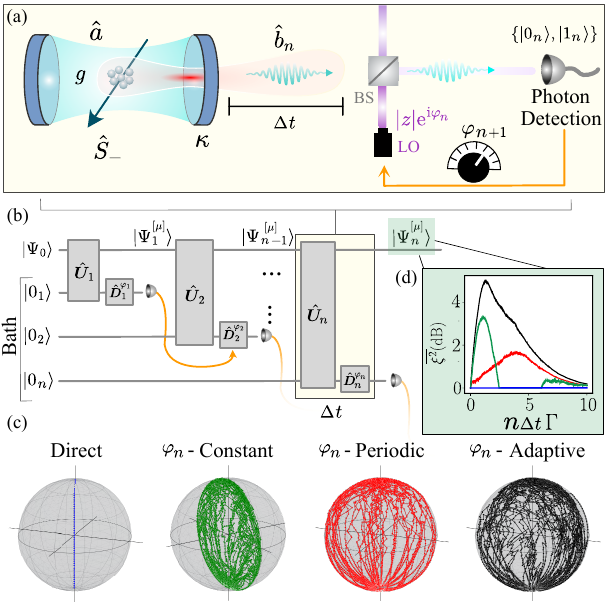}
    \caption{(a) Schematic setup: $N$ emitters couple homogeneously (effective spin-$S=N/2$) to a single bad cavity mode $\hat a$ (decay rate $\kappa$) with a single port. The time-binned photon modes, $\hat b_n$, are measured in a basis which is set by interference with a local oscillator (LO) with tunable phase $\varphi_n$. $\varphi_{n+1}$ can be time-dependently modified, using feedback from the $n$-th measurement. (b) Circuit representation: the emitter state $\ket{\Psi_0}$ entangles with time-binned modes (via $\hat U_n$). The measurement bases are changed with displacement operators $\hat{{D}}^{\varphi_{n}}_{n}$ and followed by projective single-photon  measurements (basis $\{\ket{0_{n}},\ket{1_{n}}\}$). The feedback can adaptively modify $\hat{{D}}^{\varphi_{n+1}}_{n+1}$. (c) Evolution of quantum trajectories under different protocols for $\varphi_n$ (see text), starting from a fully inverted state ($\theta = 0$). (d) Corresponding evolution of the trajectory-averaged spin squeezing. Parameters for (c-d): $N=10$, $n_T = 100$ trajectories, $\Delta t\Gamma = 10^{-3}$, $|\alpha_n| = 0.1$ (see text).}
    \label{fig:1}
\end{figure}

\customsection{Weak measurement setup}We consider $N$ two-level emitters coupled to a single intra-cavity mode, $\hat{a}$, using a Tavis-Cummings Hamiltonian, $\hat{{H}}_{\mathrm{TC}}=g(\hat{{S}}_{+}\hat{a}+\hat{a}^{\dagger}\hat{{S}}_{-})$. Here, $\hat S_\pm \equiv \sum_{j} \hat \sigma_j^\pm$ are  collective spin operators, and $g$ is the individual emitter-cavity coupling strength. Our goal is to effectively perform a continuous weak measurement of mode $\hat a$. One natural way to achieve this is to consider a cavity with a single port in the bad-cavity regime, i.e.~with cavity decay rate $\kappa \gg g\sqrt{N}$ [see sketch in Fig.~\ref{fig:1}(a)]. In this parameter regime the cavity mode can be adiabatically eliminated such that the atomic state is given by $\hat{a}\approx ({2g}/{\mi\kappa}) \hat{{S}}_{-}$~\cite{Walls_Milburn_2008}. In our scheme, we repeatedly perform a measurement on the emitted photon after  time-steps of fixed length $\Delta t$. The time-steps are chosen such that $\kappa^{-1} \ll \Delta t \ll (N^2\gamma /4)^{-1}$, with $\gamma \equiv 4 g^2/\kappa$  ($\Gamma \equiv N \gamma$) the effective individual (collective) decay rate. We define photon modes for each discrete time-bin $[t_n, t_n + \Delta t]$ as $\hat b_{n} \equiv \int_{t_n}^{t_{n+1}} dt\, \hat a_{\rm out}(t) / \sqrt{\Delta t}$, using input-output relations~\cite{Collett_1985,Ritsch_2013,Ciccarello_2017, Blaha_2022}. The dynamics is then coupling the emitters with the $n$-th time-bin mode through the effective Hamiltonian $\hat{{H}}_{n}=\mi\sqrt{{\gamma}/{\Delta t}}\left(\hat{{S}}_{+}\hat{b}_{n}-\hat{{S}}_{-}\hat{b}^{\dagger}_{n}\right)$. Physically this implies that at most a single photon is created in $n$-th bin due to the short interaction with the emitters governed by the unitary $\hat{{U}}_{n}=\me^{-\mi \hat{{H}}_{n} \Delta t}$~\cite{Ciccarello_2022}.  Initially, all time-binned modes and the emitters are uncorrelated, $\ket{\Theta_{0}}=\ket{\Psi_{0}}\otimes \left(\bigotimes_{n}\ket{0_{n}}\right)$, with $\ket{\Psi}_{0}$ the initial emitter state and $\ket{0_{n}}$ the vacuum of mode $n$. $\hat U_n$ entangles the ensemble with the mode $\hat b_n$, and our scheme relies on repeated measurements of the modes $\hat b_n$. As initial states, we consider separable coherent spin states (CSS) with a variable tilt angle $\theta$,
$\ket{\Psi_{0}}=\bigotimes _{j}[\cos{(\theta}/{2)}\ket{e}+\sin{(\theta}/{2})\ket{g}]$
with $\theta \in [0,\pi]$. Furthermore, we define the Dicke states $\ket{m}$ as symmetrized states with $m$ excitations, so for $\theta =0$, $\ket{\Psi_0} = \ket{N}$.

\customsection{Measurement basis choice}To control the measurement basis of $\hat b_n$, the output mode can be mixed with a   local oscillator (LO) $z_{n}=|z|\me^{\mi \varphi_{n}}$ on a beam splitter [see Fig.~\ref{fig:1}(a)]. This produces an effective displacement $\hat{{D}}^{\varphi_{n}}_{n}=\me^{\alpha_{n} \hat{b}^{\dagger}_{n}-\alpha^{*}_{n}\hat{b}_{n}}$ of the $n$-th mode, where $\alpha_{n}=\mi z_{n} \sqrt{r}$ and $r\ll 1$ is the beam splitter reflectivity~\cite{Paris_1996,Milburn_Wiseman_2009}. Then, a projective measurement in the single photon basis $\{\ket{0_{n}},\ket{1_{n}}\}$ is equivalent to measuring the mode in the  basis $\{\ket{+_{n}}=(\ket{0_{n}}+\alpha^{*}_{n}\ket{1_{n}})/\sqrt{1+|\alpha_{n}|^{2}}$, $\ket{-_{n}}=(\ket{1_{n}}-\alpha_{n}\ket{0_{n}})/\sqrt{1+|\alpha_{n}|^{2}}\}$. The protocols described in this paper rely on controllably changing this basis via a time-dependent choice of the LO phase $\varphi_n$.

\customsection{Trajectories}Each realization of this protocol over $n$ time-steps leads to a trajectory $\mu$. The combined system-bath trajectory is $|\Theta^{[\mu]}_{n}\rangle=(\hat{{D}}^{\varphi_{n}}_{n}\hat{{U}}_{n})\hdots(\hat{{D}}^{\varphi_{1}}_{1}\hat{{U}}_{1})\ket{\Theta_{0}}=\sum_{k_{n}}\sum_{k_{n-1}}\hdots\sum_{k_{1}}[\hat{{F}}_{k_{n}}\hat{{F}}_{k_{n-1}}\hdots\hat{{F}}_{k_{1}}\ket{\Psi_{0}}]\bigotimes_{j=1}^{n}\ket{k_{j}}$, where $k_{j}\in \{0_{j},1_{j}\}$. We have introduced the generalized Kraus operators acting on the emitters, $\hat{{F}}_{k_{n}}\equiv \delta_{k_{n},0_{n}} (\hat{{M}}_{0_{n}} - \alpha^*_n \hat{{M}}_{1_{n}})+\delta_{k_{n},1_{n}} (\hat{{M}}_{1_{n}} + \alpha_n \hat{{M}}_{0_{n}})$, which satisfy $\sum_{k_{n}}\hat{{F}}^{\dagger}_{k_{n}}\hat{{F}}_{k_{n}}=\id$, with the ``bare quantum jump'' Kraus operators $\hat{{M}}_{0_{n}}\equiv(\id -{\gamma \Delta t}\hat{{S}}_{+}\hat{{S}}_{-}/2)$ and $\hat{{M}}_{1_{n}}\equiv-\sqrt{\gamma \Delta t}\hat{{S}}_{-}$. We remain in the limit $\Gamma |\alpha_{n}|^{2} \Delta t \ll 1$ of at most a photon per time bin (see \cite{SM}). For a given measurement record $\{k_{1},k_{2},\hdots,k_{n}\}$ the normalized trajectory state of the emitters is given by 
\begin{align}
    \ket{\Psi^{[\mu]}_{n}}= \frac{\hat{{F}}_{k_{n}}\hdots\hat{{F}}_{k_{1}}\ket{\Psi_{0}}}{\sqrt{p_{k_{n}\hdots k_{1}}}},
    \label{eq:traj}
\end{align}
with $p_{k_{n}\hdots k_{1}}$ $=$ $\bra{\Psi_{0}}\hat{{F}}^{\dagger}_{k_{1}}\hdots\hat{{F}}^{\dagger}_{k_{n}}\hat{{F}}_{k_{n}}\hdots\hat{{F}}_{k_{1}}\ket{\Psi_{0}}$ its corresponding probability. Our scheme is sketched as a quantum circuit in Fig.\ref{fig:1}(b): It can be considered as an experimental implementation of a quantum trajectory algorithm with variable Kraus operator choice~\cite{Rosario_2025}.

We note that the measurement induced trajectory evolution of Eq.\eqref{eq:traj} is  equivalent to a description in terms of stochastic differential equations~\cite{Milburn_Wiseman_2009}. Taking a single evolution step at time $t_n$, with probability $p_1$ of applying the Kraus operator $\hat{{F}}_{1_{n}}$, i.e.~of detecting a photon, the stochastic modification of the conditional density matrix can be expressed as~\cite{SM}: $\Delta \hat{\rho}=\Delta t\gamma \hat{\mathcal{L}}[\hat{{S}}_{-}]\hat{\rho} +\Delta t\sqrt{\gamma}\hat{\mathcal{H}}[\beta^{*}_{n}\hat{{S}}_{-}]\hat{\rho}\left(1-dN/p_{1}\right)+\Delta t\gamma \langle \hat{{S}}_{+}\hat{{S}}_{-}\rangle\hat{\mathcal{J}}[\hat{{S}}_{-}]\hat{\rho}\left(dN/p_{1}-1\right)$. Here, we have introduced the Lindbladian $\hat{\mathcal{L}}[\hat{O}]\hat{\rho}=\hat{O}\hat{\rho}\hat{O}^{\dagger}-\frac{1}{2}\{\hat{O}^{\dagger}\hat{O},\hat{\rho}\}$, the super-operators $\hat{\mathcal{H}}[\hat{O}]\hat{\rho}=\hat{O}\hat{\rho}+\hat{\rho}\hat{O}^{\dagger}-\mathrm{tr}[(\hat{O}+\hat{O}^{\dagger})\hat{\rho}]\hat{\rho}$ and  
$\mathcal{J}[\hat{O}]\hat{\rho}={\hat{O}\hat{\rho}\hat{O}^{\dagger}}/{\mathrm{tr}[\hat{O}\hat{\rho}\hat{O}^{\dagger}]}-\hat{\rho}$, as well as $\beta_{n}=\alpha_{n}/\sqrt{\Delta t}$. $dN$ is a binary random variable  with average value $\mathbb{E}[dN]=p_{1}$. For $\beta_n \neq 0$ at all times, in the continuous limit $\Delta t\to 0$, the dynamics follows a standard homodyne stochastic differential equation,
$
\nonumber d \hat{\rho} =
 \Gamma \hat{\mathcal{L}}[\hat{{S}}_{-}]\hat{\rho}dt +\sqrt{\Gamma}\hat{\mathcal{H}}[\me^{-\mi \varphi_{n}}\hat{{S}}_{-}]\hat{\rho}dW,
$
with Wiener increment $dW$~\cite{SM}.

Averaging over the measurement record leads to the unconditional master equation dynamics,
\begin{align}
    \frac{d}{dt}\hat{\rho}=\gamma \hat{\mathcal{L}}[\hat{{S}}_{-}]\hat{\rho}.
    \label{eq:master}
\end{align}
Within the $n$-th bin, the density matrix is
$\hat{\varrho}(t_n)=\mathrm{lim}_{n_{T}\rightarrow \infty} \sum_{\mu}^{n_{T}}|{\Psi_n^{[\mu]}}\rangle\langle{\Psi_n^{[\mu]}}|/{n_{T}}$. We note that Eq.~\eqref{eq:master} describes the usual dynamics of $N$ two-level emitters undergoing collective Dicke superradiant decay.

\begin{figure*}[tb]
\includegraphics[width=\textwidth]{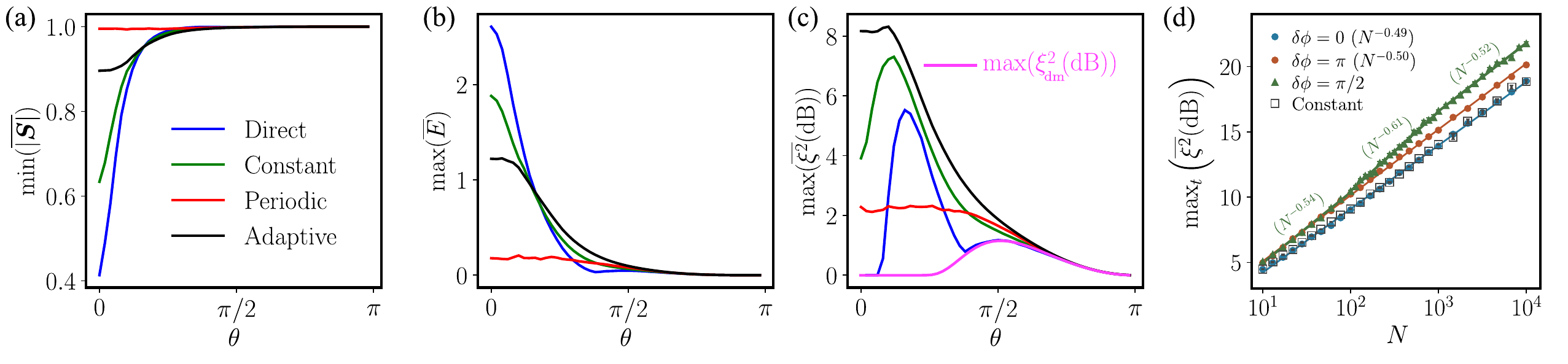}
    \caption{Dependence on the initial CSS tilt $\theta$ of: (a) minimum trajectory spin length, (b) maximum trajectory entanglement, and (c) maximum trajectory spin squeezing. Different unravelings corresponding to different photon-measurement basis choices are compared (see text). Panels (a--c) use $N=50$, $n_T=10^4$ trajectories, $\Gamma\Delta t=10^{-3}$, and $\abs{\alpha_n}=0.1$. The magenta line in (c) gives the squeezing of the unconditional state. (d) Peak ensemble squeezing $\max_t[-10\log_{10}\overline{\xi^2(t)}]$ versus atom number for a fully inverted initial state. Open squares denote a constant laboratory LO phase. Circles and triangles denote adaptive feedback at the indicated offsets $\delta\phi$. Solid lines show fits to $\min_t\overline{\xi^2(t)}\propto N^{-p}$ over all 25 sizes for $0$ and $\pi$ and separately over each decade for $\pi/2$. The $0$ and $\pi$ series use 1000 trajectories per size.}
    \label{fig:2}
\end{figure*}

\smallskip

\customsection{Trajectory entanglement \& spin-squeezing}Let us now discuss the physical properties of the trajectory states of Eq~\eqref{eq:traj}, and how they can be manipulated through the choice of the measurement basis. To gain geometric intuition on the states nature, we define the normalized spin length $|{\boldsymbol{S}}|_{\mu}=2\sqrt{\langle \hat{{S}_{x}}\rangle^{2}_{\mu}+\langle \hat{{S}_{y}}\rangle^{2}_{\mu}+\langle \hat{{S}_{z}}\rangle^{2}_{\mu}} / N$, with $\langle \bullet \rangle _{\mu}$ the expected value of $\bullet$ along trajectory $\mu$. $|{\boldsymbol{S}}|_{\mu}$  estimates the proximity to the collective Bloch sphere surface ($| {\boldsymbol{S}}|_{\mu}=1$), as sketched in Fig.~\ref{fig:1}(c). We use the notation $\overline{\mathcal{Q}}=\sum_{\mu=1}^{n_{T}}\mathcal{Q}_{\mu}/{n_{T}}$ for the average of a scalar quantity $\mathcal{Q}$ over a set of $n_{T}$ trajectories.

We further analyze the von Neumann trajectory entanglement entropy (TE)~\cite{Preisser_2023} for an equal bipartition, defined as $E_\mu=-\sum_{x=1}s_{x}\text{log}_{2}(s_{x})$, with $s_{x}$ the eigenvalues of the reduced density matrix $\hat{\varrho}_{N/2}=\text{tr}_{N/2}(|{\Psi_n^{[\mu]}}\rangle\langle{\Psi_n^{[\mu]}}|)$. The trace is taken over half of the ensemble of emitters. Importantly, $\overline{E}$ is not a genuine measure of entanglement on the density matrix level, but provides an upper bound to the entanglement of formation~\cite{Hill_1997}.

We quantify spin squeezing by the Kitagawa-Ueda parameter~\cite{Kitagawa_1993}: 
\begin{align}
    \xi^{2}_\mu=\frac{4}{N}\text{min}_{\hat{n}_{\perp}}[(\Delta \hat{{S}}_{\hat{n}_{\perp}})^{2}],
    \label{eq:Kita_Ueda}
\end{align}
with $\hat{{S}}_{\hat{n}_{\perp}}={\boldsymbol{S}}\cdot \hat{n}_{\perp}$, $\boldsymbol{S}=(\hat{{S}}_{x},\hat{{S}}_{y},\hat{{S}}_{z})$ and $\hat{n}_{\perp}$ the unit vectors orthogonal to the mean spin direction $\langle {\boldsymbol{S}} \rangle_\mu$. Note that the variance is here computed along a single trajectory, $(\Delta \hat{{S}}_{\hat{n}_{\perp}})^{2} = \langle \hat{{S}}_{\hat{n}_{\perp}}^2 \rangle_\mu - \langle \hat{{S}}_{\hat{n}_{\perp}} \rangle_\mu^2$. We also compute the spin squeezing at the density matrix level, $\xi_{{\rm dm}}^{2}$, for which the expectation values correspond to $\langle \bullet \rangle = {\rm tr}[\bullet \, \hat \rho(t_n)]$. The condition $\xi^{2}_{\mu,{\rm dm}} <1$ is not only a witness of entanglement, it also quantifies how the state may beat the standard quantum limit in precision measurements~\cite{Nori_2010,Rey_2020,Franke_2023,Huang_2024}. The spin squeezing is hereafter expressed on a logarithmic scale, $\xi_{\mu,{\rm dm}}^{2}(\mathrm{dB})=-10\mathrm{log}_{10}(\xi^{2}_{\mu,{\rm dm}})$.

In what follows, we analyze the conditional trajectory dynamics under different protocols for the time-dependent change of the LO phase and amplitude.

\customsection{Non-adaptive protocols} Let us first discuss a choice for $\varphi_n$ which does not rely on active feedback. From the trajectory dynamics within a time-window $n\Delta t \Gamma \in [0,10]$, several quantities are computed, as a function of $\theta$ and for a system with $N=50$ emitters: (a) the minimum of the trajectory spin length achieved in the dynamics $\min(\overline{|{\boldsymbol{S}}|})$;  (b) the maximally achieved TE $\max(\overline{E})$; and (c) the maximally achieved spin-squeezing $\max(\overline{\xi^2}({\rm dB}))$, as presented in Fig.~\ref{fig:2}(a)-(c).

First, we remark that switching off the LO ($\alpha_n=0$), which we denote \textit{direct} scenario, corresponds to standard photodetection and leads to the quantum-jump unraveling of Eq.~\eqref{eq:master} with Kraus operators $\hat{{M}}_{0_{n}}\ket{m}\propto \ket{m}$ and $\hat{{M}}_{1_{n}}\ket{m}\propto\ket{m-1}$. For a fully inverted state ($\theta=0$), trajectories evolve through entangled Dicke states~\cite{Dicke_1954, Rosario_2025, Bassler_2025}. Correspondingly, as shown in Fig.~\ref{fig:1}(c) (blue lines), the conditional states evolve through the center of the Bloch sphere, following the Dicke ladder $|{N^{[\mu]}}\rangle\rightarrow |{(N-1)^{[\mu]}}\rangle\rightarrow \cdots|{m^{[\mu]}}\rangle\cdots\rightarrow |{1^{[\mu]}}\rangle\rightarrow|{0^{[\mu]}}\rangle$. Then, the trajectory averaged spin length becomes small $|{\boldsymbol{S}}| < 1$ [see Fig.~\ref{fig:2}(a)], while large values of averaged  TE are produced [panel (b)]: For each pure Dicke entangled state, the entanglement entropy over the bipartition $N/2:N/2$ scales as $E_{\mu}\sim \frac{1}{2}\log_{2}{N}$~\cite{Latorre_2005}.  Furthermore, no spin squeezing is produced [Fig~\ref{fig:1}(d)], since for pure Dicke states, $\xi^{2}={2m(N-m)}/{N}+1\geq 1$~\cite{SM}. Finally, with increasing $\theta$, the trajectories remain closer to the Bloch sphere surface [see Fig.~\ref{fig:2}(a)], while the averaged TE gradually vanishes [panel (b)]. In contrast, spin squeezing is only being produced for low tilts, with a maximum reached at $\theta \approx \pi/4$. We note that for tilt angles close to the equator, also at the density matrix level spin squeezing ($\xi^2_{\rm dm}$) persists [panel (c)].

Let us now consider a finite LO amplitude, $|\alpha_n| = 0.1$, with a phase $\varphi_n$ \textit{constant} in time. This corresponds to a standard homodyne unraveling, where a fixed-phase quadrature of the beating field is measured. In this scenario the trajectories remain confined in a plane, i.e.~each trajectory $\mu$ follows a path with a fixed azimuthal angle, $\phi^S_{\mu,n} \equiv \arctan(\langle \hat S_y \rangle_\mu/\langle \hat S_x \rangle_\mu) = {\rm const.}$ [see Fig.~\ref{fig:1}(c)]. Trajectories for sufficiently small $\theta$ evolve through the Bloch sphere [Fig.~\ref{fig:2}(a)] and feature considerable TE as well as finite spin-squeezing [Fig.~\ref{fig:2}(b) and (c)]. Trajectory spin-squeezing is optimal for a finite small tilt, while TE decreases with $\theta$. We note that the phase $\phi^{S}_{\mu,n}$ is directly connected to the initial LO phase, $\varphi_1$. For a constant LO phase, $\varphi=\varphi_{n}\ \forall n$, the mean spin direction of trajectory $\mu$ at step $n$ satisfies $\phi^{S}_{\mu,n}=-(\varphi+\pi/2)\ \ (\mathrm{mod}\ \pi)$, which restricts the trajectories to a plane (see~\cite{SM}). The LO phase thus acts as a reference phase, and we here consider the initial value of $\phi_1 \equiv 0$ -- experimentally,  the LO is assumed to remain phase-stable across multiple experimental runs.

Finally, we consider a \textit{periodic} series of LO phases, according to $\varphi_{n+1} = (n-1) \pi / N \,\, ({\rm mod} \, 2\pi)$, continuously rotating the measurement basis. We find that such distribution of the azimuthal phases maps the atomic quantum trajectories to states near coherent spin states, leading to a low-entanglement unraveling [Fig.~\ref{fig:2}(b)] close to the Bloch sphere surfaces [Fig.~\ref{fig:2}(a)]. This corresponds to trajectories close to the entanglement-free density matrix mixture discovered in~\cite{Wolfe_2014,Rosario_2025,Bassler_2025,Zhang_2025}. Accordingly, the TE remains small for all $\theta$, however we note, that small finite trajectory spin-squeezing can be produced [Fig.~\ref{fig:2}(c)]. This becomes apparent when analyzing the Kraus operator $\hat{{F}}_{k_{n}}\approx \me^{(2k_{n}-1)\mi\sqrt{\Delta t \Gamma}\me^{-\mi \varphi_{n}}\hat{{S}}_{-}}\me^{-\frac{1}{2}\Delta t \gamma \hat{{S}}_{+}\hat{{S}}_{-}+\frac{1}{2}\Delta t \gamma\me^{-2\mi \varphi_{n}}\hat{{S}}^{2}_{-}} /{\sqrt{2}}$ over a time-bin of $2N$ steps, i.e., $\hat{{F}}_{k_{2N}}\hat{{F}}_{k_{2N-1}}\hdots\hat{{F}}_{k_{1}} \sim\me^{f(\varphi_{1},\hdots,\varphi_{2N})\mi\sqrt{\Delta t \gamma}\hat{{S}}_{-}}\me^{-N\Delta t \gamma\hat{{S}}_{+}\hat{{S}}_{-}}$ with $f(\varphi_{1},\hdots,\varphi_{2N})$ a phase factor. This reveals that the spin-squeezing inducing term $\hat{{S}}^{2}_{-}$ vanishes under periodic phase selection. Instead, the atomic trajectory undergoes a slight squeezing deformation, followed by a rotation (see~\cite{SM}).

\customsection{Adaptive squeezing optimization}The main proposal of our work is to adaptively modify the angles $\varphi_n$ based on feedback from the measurement record to control and enhance the trajectory spin squeezing $\xi_\mu^2$. More specifically, we choose the LO phase at time step $n+1$ from the measurement at step $n$, where we compute the azimuthal phase of the collective spin, and set $\varphi_{n+1} = - \phi^S_{\mu,n}$. The effect of this feedback loop can be understood by analyzing the positive operator-valued measure  $\nonumber\hat{{F}}^{\dagger}_{k_{n+1}}\hat{{F}}_{k_{n+1}}\propto (\sin{\varphi_{n+1}}\hat{{S}}_{x}+\cos{\varphi_{n+1}}\hat{{S}}_{y})$ for both $k_{n+1}\in \{0_{n+1},1_{n+1}\}$. By setting the LO phase to $\varphi_{n+1}= - \phi^S_{\mu,n}$, this measure operator probes the quadrature orthogonal to the mean spin direction $ \langle\boldsymbol{{S}}\rangle_{\mu}/|\langle \boldsymbol{{S}} \rangle_{\mu}|$ at step $n$: It thus acquires information on the orthogonal quadrature, which in turn enhances the spin squeezing (see~\cite{SM} for details). Performing this protocol we find that trajectories stay close to the Bloch sphere surface, even for small tilt angles, while TE remains low. At the same time, trajectory spin squeezing becomes larger than in any other protocol for all $\theta$, and is especially large for small initial tilts $\theta \lesssim \pi/3$. 

For a fully inverted initial state ($\theta=0$), Fig.~\ref{fig:2}(d) compares the constant-phase protocol with adaptive feedback at three phase offsets, $\arg\alpha_n=\arg\langle\hat S_-\rangle_\mu+\delta\phi$. We use pilot-optimized measurement settings for each adaptive offset (see \cite{SM}). The constant-phase protocol and adaptive feedback at $\delta\phi=0$ give nearly the same peak squeezing over the range studied, with $\min_t\overline{\xi^2(t)}$ decreasing approximately as $N^{-1/2}$. The offset $\delta\phi=\pi$ gives stronger squeezing with a similar dependence on $N$. The largest squeezing is obtained for $\delta\phi=\pi/2$. Fitting the minimum ensemble-averaged variance as $\min_t\overline{\xi^2(t)}\propto N^{-p}$ gives effective exponents $p=0.54$ for $10\leq N\leq100$, $0.61$ for $100\leq N\leq1000$, and $0.52$ for $1000\leq N\leq10^4$. The decrease is steepest in the intermediate decade. Over the largest decade, the exponent is again close to $1/2$, while the $\pi/2$ protocol retains its advantage in peak squeezing. Crucially, this scaling is not present at the density matrix level. Indeed, in that case $\max(\xi^2_{\rm dm}(\mathrm{dB}))=0$ for $\theta=0$, and the maximum value $\max(\xi^2_{\rm dm}(\mathrm{dB}))\approx 1.17$ for $\theta\approx \pi/2$ is independent of $N$~\cite{SM}. We note that also for the near-CSS unraveling and the $\varphi_n$-periodic scheme, no scaling with $N$ is present.

\customsection{Classical co-processing}The adaptive feedback relies on  trajectory expectation values of the spin directions, i.e.~$\langle \hat S_-\rangle_{\mu}$. In experiments such expectation values would only be available via massive post-selection, which is, in practice, untractable for large numbers of time bins. Therefore, we propose to aid the feedback with a classical co-processor, propagating a numerical copy of the conditional state by applying, after each detection outcome $r_n$, the corresponding Kraus operator $\hat F_{r_n}(\phi_n)$. This state is used to evaluate quantities such as $\langle \hat S_-\rangle_{\mu}$, the spin squeezing parameter, and the squeezing \textit{orientation} in real time. The estimate of $\langle \hat S_-\rangle_n$ determines the LO phase $\varphi_{n+1}$ applied in the subsequent bin. No additional measurement of the atomic state is required. Importantly, such a classical simulation conserves the permutation symmetry of the problem, and furthermore all Kraus and spin operators retain an (at most) tri-diagonal structure on the Dicke basis. Therefore, all classical co-processing can be done with complexity with at most $\mathcal{O}(N)$, and in practice in the sub-$\mu$s range for a single time-step and $N \sim 100$ on modern hardware.

\begin{figure}[tb]
    \centering
    \includegraphics[width=\linewidth]{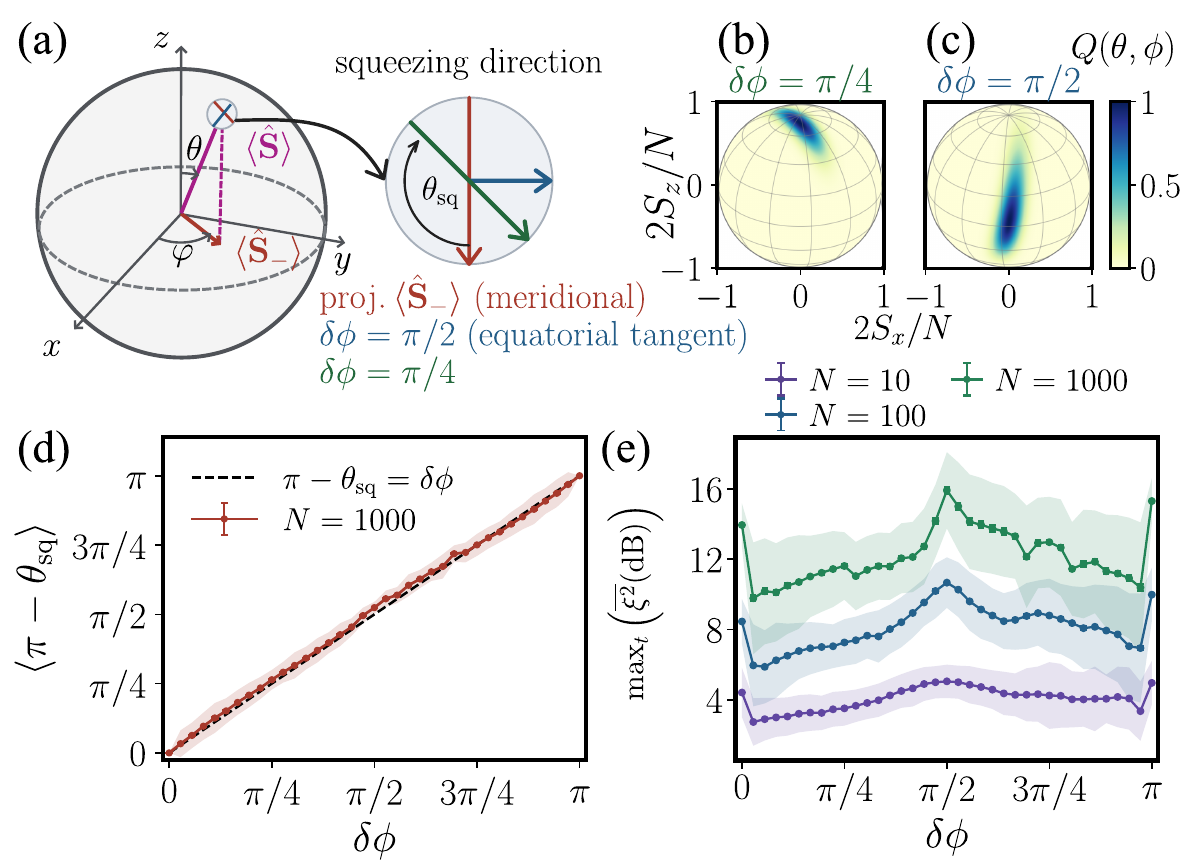}
\caption{Steering the squeezing axis with the local-oscillator phase offset $\delta\phi$ for an initially fully inverted spin. (a) The squeezing angle $\theta_{\mathrm{sq}}$ is measured from the meridional tangent toward the azimuthal tangent. The green and blue arrows indicate the directions for $\delta\phi=\pi/4$ and $\pi/2$, respectively. (b,c) Single-trajectory SU(2) Husimi $Q$ functions for $N=100$ at the ensemble squeezing peaks for $\delta\phi=\pi/4$ ($\Gamma t=2.40$) and $\pi/2$ ($\Gamma t=4.32$). (d) Mean orientation of the minimum-variance axis for $N=1000$, evaluated at the ensemble peak time from the pilot scan. The dashed line shows $\pi-\theta_{\mathrm{sq}}=\delta\phi$. (e) Peak ensemble squeezing $\max_t[-10\log_{10}\langle\xi^2(t)\rangle]$ in dB for $N=10,100,1000$, with one Kraus update per physical bin. In (d,e), each point uses 1000 trajectories. Bands show one standard deviation across trajectories and error bars show one standard error. Figure~\ref{fig:angular_optimization} gives the pilot-optimized measurement settings.}
    \label{fig:control}
\end{figure}

\customsection{Steering the direction of squeezing}To provide practical access to the conditional spin squeezing as a resource, we propose to also adaptively control the direction of the squeezing via feedback on $\varphi_n$. We define the squeezing angle $\theta_{\mathrm{sq}}$ modulo $\pi$ by writing the minimum-variance direction in Eq.~\eqref{eq:Kita_Ueda} as $\hat n_\perp=\cos\theta_{\mathrm{sq}}\,\mathbf e_2+\sin\theta_{\mathrm{sq}}\,\mathbf e_1$, where the meridional unit tangent $\mathbf e_2$ points along increasing polar angle and the azimuthal unit tangent $\mathbf e_1$ along increasing azimuth [Fig.~\ref{fig:control}(a)]. We choose $\varphi_n$ with a fixed offset from the instantaneous collective dipole, $\arg\alpha=\arg\langle\hat{S}_{-}\rangle_{\mu}+\delta\phi=-\phi^{S}_{\mu,n}+\delta\phi$. Figure~\ref{fig:control}(d) shows that the mean orientation of the minimum-variance axis follows $\pi-\theta_{\mathrm{sq}}\simeq\delta\phi$. As the offset increases from $0$ to $\pi/2$, the squeezed axis rotates from the meridional toward the azimuthal direction. The Husimi distributions in Fig.~\ref{fig:control}(b,c) illustrate this rotation for two individual trajectories. A local expansion about a coherent spin state gives a geometric interpretation of this dependence on the feedback phase (see Supplemental Material~\cite{SM}).

\customsection{Experimental considerations}Implementing our scheme is feasible in modern atomic cavity QED setups with strontium atoms, e.g.~with a cavity tuned to the $^1S_0$--$^3P_1$ intercombination line. Considering parameters of a recent setup~\cite{Courteille_2023},  $(\kappa ,g)=2\pi (4\,\text{MHz}, 9.1\,\text{kHz})$, for $N=50$ leads to the time-step condition $40\,\text{ns} = \kappa ^{-1}\ll \Delta t\ll (4 N^2\gamma)^{-1}=0.2\mu s$. Single-photon counters commonly handle more than $10^6$ photons per second, and changing the LO phase (and amplitude) on the time scale of $1~\mu\text{s}$ is readily feasible, either with electro-optic modulators or directly acting on the current driving the laser diode. 
We note that for $N=50$, finite spin squeezing remains for detection efficiencies above $50\%$~\cite{SM}. Similarly, periodic-phase selection is robust against photon losses, as the trajectories still remain close to the Bloch sphere surface even for an efficiency of $60\%$~\cite{SM}. As the experiment does not rely on interferometry, the LO should present a good absolute phase stability, i.e.~the phase should fluctuate by much less than a radian during the complete superradiant decay lasting on the order of $10^4\Delta t=10/\Gamma \approx 400\,\mu\text{s}$, which only requires sub-kiloHertz linewidth lasers. Free-space spontaneous emission could pose a limitation for a kHz transition, however this could be lifted, and atom numbers could be strongly increased, by utilizing a cavity on the $^1S_0$--$^3P_0$ clock transition~\cite{Thompson_2018}. There, $(\kappa ,g,N)=2\pi (76\,\text{kHz}, 2\,\text{Hz}, 10^3)$, leads to $2\,\mu\text{s} \ll \Delta t\ll 189\,\mu\text{s}$ relaxing the requirements to the photon counter, but demanding more stable lasers. Lately developed setups using variable atom placement with optical tweezer trapping could further enhance the flexibility of our scheme~\cite{Grinkemeyer_2025,Santis_2026, Picot_2026}.

\customsection{Conclusion $\&$ perspectives} When an atomic ensemble emits into a common mode, the outgoing photons are entangled with the ensemble. Here, we analyzed how measuring the emitted photons in a given basis confines the measurement-outcome conditional states to trajectories with specific characteristics. We have introduced means to control the entanglement between emitters, using solely a time-dependent control of the photon measurement-basis. We have demonstrated that decay dynamics can either be forced through entangled Dicke states, or almost-separable states instead. An adaptive choice of measurement basis can enhance spin squeezing, control its orientation, and improve its scaling with $N$. While usually, conditional dynamics relies on post-selection, our scheme can be realized with a classical co-processor. Having knowledge of the state, together with the directional squeezing control, makes our approach particularly interesting for metrology applications. Experimentally, feedback schemes that rely on measurement-dependent system pulses have already been successfully implemented~\cite{Cox_2016,Vladan_2019}. Our protocol offers yet another knob for collective quantum correlation control, using feedback control on the photons instead. In the future it would be interesting to combine this idea with system feedback schemes and local control that breaks the permutation symmetry of the system. On an analytical level it would interesting to shed light on the system-size scaling behaviors of entanglement and spin-squeezing under (non-)adaptive unraveling schemes and its interplay with spontaneous emission and dephasing~\cite{Bassler_2026, Rassaert_2026}.

\begin{acknowledgments}
{\it Acknowledgments.---} We acknowledge fruitful discussions with Luiz O.~R.~Solak and Claudiu Genes.
Work in Strasbourg has been supported by the ERC Consolidator project MATHLOCCA (Grant nr.~101170485), and received financing from the French National Research Agency under the France 2030 program ANR-23-PETQ-0002 (PEPR project QUTISYM) and project ANR-21-ESRE-0032 (PEPR project aQCess). P.R., P.W.C., and R.B. acknowledge the financial support of the São Paulo Research Foundation (FAPESP) (Grants No. 2022/12382-4, 2024/05564-4, 2023/03300-7, 2022/00209-6). CAPES-COFECUB (CAPES, Grant No. 88887.711967/2022-00 and COFECUB, Grant No. Ph 997/23), and from the Brazilian CNPq (Conselho Nacional de Desenvolvimento Científico e Tecnológico), Grants No. 313632/2023-5 and 403653/2024-0. N.B. gratefully acknowledges the computing time provided on the high-performance computer Lichtenberg II at TU Darmstadt, funded by the German Federal Ministry of Research, Technology and Space (BMFTR) and the State of Hesse.

\end{acknowledgments}

\bibliography{bib.bib}

\onecolumngrid
\newpage
\begin{center}

{\large{ {\bf Supplemental Material for: \\ Photon measurement-basis controlled spin-squeezing in superradiant decay}}}

\setcounter{page}{1}

\end{center}

\appendix

\section{Local picture of squeezing-axis steering}

In order to gain analytical insight into the projection realized by the Kraus operators $\hat{F}_{0},\hat{F}_{1}$ we perform a Holstein Primakoff expansion of the spin algebra around the current mean spin direction of the quantum state. We parameterize the instantaneous mean-spin direction by
\begin{align}
    {\boldsymbol{S}}
    &=(\sin\theta^{S}\cos\phi^{S},\sin\theta^{S}\sin\phi^{S},\cos\theta^{S}),
\end{align}

We define the local basis
\begin{align}
\mathbf e_\parallel&=(\sin\theta^{S}\cos\phi^{S},\sin\theta^{S}\sin\phi^{S},\cos\theta^{S}),\\
\mathbf e_2&=(\cos\theta^{S}\cos\phi^{S},\cos\theta^{S}\sin\phi^{S},-\sin\theta^{S}),\\
\mathbf e_1&=(-\sin\phi^{S},\cos\phi^{S},0),
\end{align}
which splits the spin into a parallel component $\mathbf e_\parallel$ and two transverse components $\mathbf e_2$ (meridional) and $\mathbf e_1$ (azimuthal). We then define a local spin algebra associated with these vectors $S_\parallel=\mathbf e_\parallel\cdot\mathbf S, S_2=\mathbf e_2\cdot\mathbf S, S_1=\mathbf e_1\cdot\mathbf S$ with explicit expressions

\begin{equation}
\begin{aligned}
    \hat{S}_\parallel&=\sin\theta^{S}\cos\phi^{S}\hat{S}_x+\sin\theta^{S}\sin\phi^{S}\hat{S}_y+\cos\theta^{S}\hat{S}_z,\\
    \hat{S}_2&=\cos\theta^{S}\cos\phi^{S}\hat{S}_x+\cos\theta^{S}\sin\phi^{S}\hat{S}_y-\sin\theta^{S}\hat{S}_z,\\
    \hat{S}_1&=-\sin\phi^{S}\hat{S_x}+\cos\phi^{S}\hat{S_y}.
\end{aligned}
\end{equation}
Hence, defining a local lowering operator $S_+^{\mathrm{loc}}=S_2+\mi S_1, S_-^{\mathrm{loc}}=S_2-\mi S_1$, it explicitly becomes
\begin{equation}
    \hat{S}_{-}=\me^{-\mi\phi^{S}}\left[\sin\theta^{S} \hat{S_\parallel}+\frac{\cos\theta^{S}-1}{2}S_+^{\mathrm{loc}}+\frac{\cos\theta^{S}+1}{2}S_-^{\mathrm{loc}}\right].
\end{equation}

First, we determine the action of the Kraus operators $\hat{F}_{0}$ and $\hat{F}_{1}$ on a coherent spin state pointing in direction $\hat{S}_\parallel$. To this end, we denote this CSS as $\ket{0}=\ket{J,J}_{\mathrm{loc}}$ such that $\hat{S}_\parallel\ket{0}=J\ket{0}$ and $S_-^{\mathrm{loc}}\ket{0}=\sqrt{2J}\ket{1}$. We now note that, if we neglect the nonlinear term proportional to $\hat{S_+}\hat{S_-}$
\begin{equation}
    \hat{F}_k\propto 1+\lambda_k\me^{\mi\phi^{S}-\mi\delta\phi}\hat{S}_-,
\qquad
\lambda_0=|\alpha|\sqrt{\Gamma dt},
\qquad
\lambda_1=-\frac{\sqrt{\Gamma dt}}{|\alpha|},
\end{equation}
where we divided out $\alpha$ in $\hat{F}_{1}$ since the state is normalized after the action regardless. Using the expression of $\hat{S}_{-}$ in the local basis we hence find
\begin{equation}
\hat{F}_k\ket{0}\propto\ket{0}+\beta_k\ket{1}.
\end{equation}

with coefficients
\begin{equation}
\beta_k=\frac{\lambda_k\sqrt{J/2}(1+\cos\theta^{S})\me^{-\mi\delta\phi}}{1+\lambda_kJ\sin\theta^{S}\,\me^{-\mi\delta\phi}}\approx\lambda_k\sqrt{\frac{J}{2}}(1+\cos\theta^{S})\me^{-\mi\delta\phi}.
\end{equation}

Thus, the approximate normalized post-measurement state becomes
\begin{equation}
    \ket{\psi}_k=\left(1-\frac{\abs{\beta_k}^2}{2}\right)\ket{0}+\beta_k\ket{1}.
\end{equation}
Comparing this expression to the expansion for a squeezed, displaced state with squeezing parameter $\zeta_k$,
\begin{equation}
D(\beta_k)S(\zeta_k)\ket{0}\simeq\left(1-\frac{|\beta_k|^2}{2}\right)\ket{0}+\beta_k\ket{1}+\frac{\beta_k^2-\zeta_k}{\sqrt{2}}\ket{2},
\end{equation}
we see that setting $\zeta_k=\beta_k^2$ cancels the $\ket{2}$ component, as in the approximate post-measurement state above. In this picture, $\beta_k$ is proportional to $\me^{-\mi\delta\phi}$ with a real, outcome-dependent prefactor. The corresponding ellipse therefore has orientation $\arg(\zeta_k)/2=-\delta\phi$ modulo $\pi$ for either outcome. This provides a geometric interpretation of Fig.~\ref{fig:control}(d). For a tilted spin, the $\hat S_+\hat S_-$ term omitted in the local argument can also contribute to the $\ket{2}$ amplitude at the same order in $\Delta t$. Figure~\ref{fig:control}(d) gives the orientation obtained from the full trajectory dynamics.

\section{Kraus operators derivation}
In the discrete time approximation, the
overall time $t$ is split into $n$ shorter intervals $dt$, such that $t=n\Delta t$ (and $t_{m}=mdt$ with $m=1,2,\hdots,n$), where each field mode $m$ interacts with the atoms only once during a time window $\Delta t$. Let the interaction between the atoms and the $m$-bin-mode be given by $\hat{{H}}_{m}$. Then for an initial total state $\ket{\Psi_{0}}\otimes \bigotimes_{m} \ket{0_{m}}$, we obtain after $n$-time-bins with unitary $\hat{{U}}_{m}=\me^{-\mi \hat{{H}}_{m}\Delta t}$, the total evolution is given by
\begin{align}
    \nonumber &\hat{{U}}_{n}\hat{{U}}_{n-1}\hdots\hat{{U}}_{1}\ket{\Psi_{0}}\otimes \left(\bigotimes_{m} \ket{0_{m}}\right)\\
    \nonumber&=\sum_{k_{n}}\sum_{k_{n-1}}\hdots\sum_{k_{1}}\bra{k_{n}}\hat{{U}}_{n}\ket{0_{n}}\bra{k_{n-1}}\hat{{U}}_{n-1}\ket{0_{n-1}}\hdots\bra{k_{1}}\hat{{U}}_{1}\ket{0_{1}}\ket{\Psi_{0}}\otimes \left(\bigotimes_{m}\ket{k_{m}}\right)\\
    &=\sum_{k_{n}}\sum_{k_{n-1}}\hdots\sum_{k_{1}}\hat{{M}}_{k_{n}}\hat{{M}}_{k_{n-1}}\hdots\hat{{M}}_{k_{1}}\ket{\Psi_{0}}\otimes \left(\bigotimes_{m}\ket{k_{m}}\right)
    \label{eq:naive_CM}
\end{align}
where we have used the completeness relation $\id=\sum_{k_{m}}\ketbra{k_{m}}{k_{m}}$ for mode $m$ in the limit of a single photon, i.e. $k_{m}\in \{{0_{m}},{1_{m}}\}$. The Kraus operators are defined as $\hat{{M}}_{k_{m}}=\bra{k_{m}}\hat{{U}}_{m}\ket{0_{m}}$. A quantum trajectory is characterized for a  specific measurement record $\{k_{1},k_{2},\hdots,k_{n}\}$, which collapses the state of the atoms onto:
\begin{align}
    \ket{\Psi}_{n}\rightarrow \hat{{M}}_{k_{n}}\hat{{M}}_{k_{n-1}}\hdots\hat{{M}}_{k_{1}}\ket{\Psi_{0}}.
\end{align}

When a displacement is  applied to the $m$-th field mode through the local oscillator, the total system then evolves as
\begin{align}
    \nonumber &(\hat{{D}}_{n}(\alpha_{n})\hat{{U}}_{n})(\hat{{D}}_{n-1}(\alpha_{n-1})\hat{{U}}_{n-1})\hdots(\hat{{D}}_{1}(\alpha_{1})\hat{{U}}_{1})\ket{\Psi_{0}}\otimes \left(\bigotimes_{m} \ket{0_{m}}\right)\\
    \nonumber&=\sum_{k_{n}}\hdots\sum_{k_{1}}\bra{k_{n}}\hat{{D}}_{n}(\alpha_{n})\hat{{U}}_{n}\ket{0_{n}}\hdots\bra{k_{1}}\hat{{D}}_{1}(\alpha_{1})\hat{{U}}_{1}\ket{0_{1}}\ket{\Psi_{0}}\otimes \left(\bigotimes_{m}\ket{k_{m}}\right)\\
    &=\sum_{k_{n}}\sum_{k_{n-1}}\hdots\sum_{k_{1}}\hat{{F}}_{k_{n}}\hat{{F}}_{k_{n-1}}\hdots\hat{{F}}_{k_{1}}\ket{\Psi_{0}}\otimes \left(\bigotimes_{m}\ket{k_{m}}\right)
\end{align}
where $\hat{{F}}_{k_{m}}=\bra{k_{m}}\hat{{D}}_{m}(\alpha_{m})\hat{{U}}_{m}\ket{0_{m}}$. Thus, for a measurement record $\{k_{1},k_{2},\hdots,k_{n}\}$, the quantum state of the atoms follows the trajectory
\begin{align}
    \ket{\Psi}_{n}\rightarrow \hat{{F}}_{k_{n}}\hat{{F}}_{k_{n-1}}\hdots\hat{{F}}_{k_{1}}\ket{\Psi_{0}}
\end{align}
Note that the same result is obtained by measuring Eq.~\eqref{eq:naive_CM} on a different basis as presented in the main text.

Let us now consider that the collision Hamiltonian of the atoms and ancilla $m$ after adiabatically eliminating the cavity takes the form $\hat{{H}}_{m}=\mi\sqrt{\frac{\gamma}{\Delta t}}\left(\hat{{S}}_{+}\hat{b}_{m}-\hat{{S}}_{-}\hat{b}^{\dagger}_{m}\right)$. The direct Kraus operators in Eq.~\eqref{eq:naive_CM} can then be written as $\hat{{M}}_{k_{m}}=(\id -\frac{\gamma \Delta t}{2}\hat{{S}}_{+}\hat{{S}}_{-})\delta_{k_{m},0_{m}}-\sqrt{\gamma \Delta t}\hat{{S}}_{-}\delta_{k_{m},1_{m}}$ and $\hat{{F}}_{k_{m}}=(\hat{{M}}_{0_{m}}-\alpha^{*}_{m}\hat{{M}}_{1_{m}})\delta_{k_{m},0_{m}}+(\hat{{M}}_{1_{m}}+\alpha_{m} \hat{{M}}_{0_{m}})\delta_{k_{m},1_{m}}$ in the limit $\Gamma |\alpha_{m}|^{2}\Delta t\ll 1$.

\subsection*{Periodic phases and low entanglement unraveling}
For the sake of the argument, we here consider $|\alpha|=1$. We then obtain the Kraus operators
$\hat{{M}}_{0}=\id -\frac{1}{2}\Delta t \gamma \hat{{S}}_{+}\hat{{S}}_{-}$ and $\hat{{M}}_{1}=-\mi\sqrt{\Delta t \gamma}\hat{{S}}_{-}$, and
\begin{align}
&\hat{{F}}_{0_{m}}=\frac{1}{\sqrt{2}}(\hat{{M}}_{0}+\me^{-\mi \varphi_{m}}\hat{{M}}_{1})= \frac{1}{\sqrt{2}}\me^{-\mi\sqrt{\Delta t \gamma}\me^{-\mi \varphi_{m}}\hat{{S}}_{-}}\me^{-\frac{1}{2}\Delta t \gamma \hat{{S}}_{+}\hat{{S}}_{-}+\frac{1}{2}\Delta t \Gamma\me^{-2\mi\varphi_{m}}\hat{{S}}^{2}_{-}}\\
&\hat{{F}}_{1_{m}}= \frac{1}{\sqrt{2}}(\hat{{M}}_{0}-\me^{-\mi \varphi_{m}}\hat{{M}}_{1})= \frac{1}{\sqrt{2}}\me^{\mi\sqrt{\Delta t \gamma}\me^{-\mi \varphi_{m}}\hat{{S}}_{-}}\me^{-\frac{1}{2}\Delta t \gamma \hat{{S}}_{+}\hat{{S}}_{-}+\frac{1}{2}\Delta t \Gamma\me^{-2\mi \varphi_{m}}\hat{{S}}^{2}_{-}}
\end{align}

Taking a time-bin of $2N$ steps, we consider that $\hat{{F}}_{0_{m}}$ is applied $a$ times and $\hat{{F}}_{1_{m}}$ $b$ times, such that $a+b=2N$:
\begin{align}
    \hat{{F}}_{k_{2N}}\hat{{F}}_{k_{2N-1}}\hdots\hat{{F}}_{k_{1}} \sim \frac{1}{\sqrt{2}}\me^{f(\varphi_{1},\hdots,\varphi_{2N})\mi\sqrt{\Delta t \gamma}\hat{{S}}_{-}}\me^{-N\Delta t \gamma \hat{{S}}_{+}\hat{{S}}_{-}+\frac{1}{2}\Delta t \gamma \left(\sum_{j=1}^{2N}\me^{-2\mi \varphi_{j}}\right)\hat{{S}}^{2}_{-}},
\end{align}
where $f(\varphi_{1},\hdots,\varphi_{2N})=\pm\me^{-\mi\varphi_{1}}\pm\me^{-\mi\varphi_{2}}+\hdots\pm\me^{-\mi\varphi_{2N}}$. The  $\pm$ notation indicates that the phase can be either positive or negative, depending on the measurement outcome. In general $f(\varphi_{1},\hdots,\varphi_{2N})\neq 0$ for periodic phases, unless $a=2N$ or $b=2N$.   For periodic phases $\varphi_{n+1} = (n-1) \pi / N \,\, ({\rm mod} \, 2\pi)$, the identity $\sum_{j=1}^{2N}\me^{-2\mi \varphi_{j}}=0$ holds, leading to
\begin{align}
    \hat{{F}}_{k_{2N}}\hat{{F}}_{k_{2N-1}}\hdots\hat{{F}}_{k_{1}} \sim \frac{1}{\sqrt{2}}\me^{f(\varphi_{1},\hdots,\varphi_{2N})\mi\sqrt{\Delta t \gamma}\hat{{S}}_{-}}\me^{-Ndt \gamma\hat{{S}}_{+}\hat{{S}}_{-}}.
    \label{eq:app_periodic}
\end{align}
 Note that this corresponds to a CSS rotation plus a slightly squeezing operation, which produces a low entanglement unraveling since the strong spin squeezing generator $\hat{S}^{2}_{-}$ has been removed. 

\section{Connection between Kraus operators and stochastic equation}

At each time step in time, the atomic quantum state can evolve following two possible paths: $\ket{\Psi^{[1]}_{n+1}}=\frac{\hat{F}_{1}\ket{\Psi_{n}}}{\sqrt{\bra{\Psi_{n}}\hat{F}^{\dagger}_{1}\hat{F}_{1}\ket{\Psi_{n}}
}}$ or $\ket{\Psi^{[0]}_{n+1}}= \frac{\hat{F}_{0}\ket{\Psi_{n}}}{\sqrt{\bra{\Psi_{n}}\hat{F}^{\dagger}_{0}\hat{F}_{0}\ket{\Psi_{n}}
}}$. The corresponding change in the state is given by
\begin{align}
  &  \Delta \hat{\rho}=\frac{\hat{F}_{0}\hat{\rho}\hat{F}^{\dagger}_{0}}{p_{0}}-\hat{\rho},\\
&\Delta \hat{\rho}=\frac{\hat{F}_{1}\hat{\rho}\hat{F}^{\dagger}_{1}}{p_{1}}-\hat{\rho}.
\end{align}
We next introduce a random variable $d N$ that can take values $1$ or $0$ with probabilities $p_{1}=\mathrm{tr}[\hat{F}_{1_{n}}\hat{\rho}\hat{F}^{\dagger}_{1_{n}}]=\frac{1}{1+|\alpha_{n}|^{2}}[\Gamma dt \langle\hat{{S}}_{+}\hat{{S}}_{-} \rangle-\sqrt{\Gamma dt}(\alpha_{n}\hat{{S}}_{+}+\alpha_{n}^{*}\hat{{S}}_{-}) +|\alpha_{n}|^{2}]$ and $p_{0}=1-p_{1}$, respectively. From a quantum channel evolution, we know that $\mathcal{E}(\hat{\rho})=\hat{F}_{0_{n}}\hat{\rho}\hat{F}^{\dagger}_{0_{n}}+\hat{F}_{1_{n}}\hat{\rho}\hat{F}^{\dagger}_{1_{n}}$, so that $\Gamma \hat{D}[\hat{{S}}_{-}]\hat{\rho}\Delta t+\hat{\rho}=\hat{F}_{0_{n}}\hat{\rho}\hat{F}^{\dagger}_{0_{n}}+\hat{F}_{1_{n}}\hat{\rho}\hat{F}^{\dagger}_{1_{n}}$, which leads to
\begin{align}
    \nonumber \Delta \hat{\rho}&=(1-d N)\left(\frac{\hat{F}_{0_{n}}\hat{\rho}\hat{F}^{\dagger}_{0_{n}}}{p_{0}}-\hat{\rho}\right)+d N\left(\frac{\hat{F}_{1_{n}}\hat{\rho}\hat{F}^{\dagger}_{1_{n}}}{p_{1}}-\hat{\rho}\right),\\
    &=(1-dN)\left(\frac{\Gamma\hat{D}[\hat{{S}}_{-}]\hat{\rho}\Delta t+\hat{\rho}-\hat{F}_{1_{n}}\hat{\rho}\hat{F}^{\dagger}_{1_{n}}}{1-p_{1}}-\hat{\rho}\right)+d N\left(\frac{\hat{F}_{1_{n}}\hat{\rho}\hat{F}^{\dagger}_{1_{n}}}{p_{1}}-\hat{\rho}\right).
\end{align}
where we have used $\hat{{F}}_{1_{n}}=\hat{{M}}_{1_{n}}+\alpha_{n}\hat{{M}}_{0_{n}}=-\sqrt{\Gamma \Delta t}\hat{{S}}_{-}+\alpha_{n}(\id -\frac{\Gamma \Delta t}{2}\hat{{S}}_{+}\hat{{S}}_{-})\approx \sqrt{\Delta t}(\beta_{n} -\sqrt{\Gamma}\hat{{S}}_{-})$, with $\beta_{n}=\alpha_{n}/\sqrt{\Delta t}$. We then obtain $p_{1}=\frac{\Delta t}{1+\Delta t|\beta_{n}|^{2}}[\Gamma  \langle\hat{{S}}_{+}\hat{{S}}_{-} \rangle+2\sqrt{\Gamma }|\beta_{n}|\langle \hat{{S}}_{\varphi}\rangle +|\beta_{n}|^{2}]\approx dt[\Gamma  \langle\hat{{S}}_{+}\hat{{S}}_{-} \rangle-\sqrt{\Gamma}(\beta_{n} \langle\hat{{S}}_{+}\rangle+\beta^{*}_{n}\langle\hat{{S}}_{-}\rangle) +|\beta_{n}|^{2}]=dt v_{c}$, with $v_{c}=\Gamma  \langle\hat{{S}}_{+}\hat{{S}}_{-} \rangle-\sqrt{\Gamma}(\beta_{n} \langle \hat{{S}}_{+}\rangle+\beta^{*}_{n}\langle\hat{{S}}_{-}\rangle) +|\beta_{n}|^{2}$. Now,

\begin{align}
    \nonumber \Delta \hat{\rho}&=(1-d N)\left(\frac{\Gamma\hat{\mathcal{L}}[\hat{{S}}_{-}]\hat{\rho}\Delta t+\hat{\rho}-(\sqrt{\Delta t}(\beta -\sqrt{\Gamma}\hat{{S}}_{-}))\hat{\rho}(\sqrt{\Delta t}(\beta^{*} -\sqrt{\Gamma}\hat{{S}}_{+}))}{1-p_{1}}-\hat{\rho}\right)+d N\left(\frac{\hat{F}_{1_{n}}\hat{\rho}\hat{F}^{\dagger}_{1_{n}}}{p_{1}}-\hat{\rho}\right),\\
    &\nonumber=(1-d N)\left(\frac{\Gamma\hat{\mathcal{L}}[\hat{{S}}_{-}]\hat{\rho}\Delta t-\Delta t|\beta_{n}|^{2}\rho +\Delta t\sqrt{\Gamma}(\beta_{n} \hat{\rho}\hat{{S}}_{+}+\beta^{*}_{n}\hat{{S}}_{-}\hat{\rho})-\Delta t\Gamma \hat{{S}}_{-}\hat{\rho}\hat{{S}}_{+}+p_{1}\hat{\rho}}{1-p_{1}}\right)\\
    &\nonumber+d N\left(\frac{\Delta t|\beta_{n}|^{2}\rho -\Delta t\sqrt{\Gamma}(\beta_{n} \hat{\rho}\hat{{S}}_{+}+\beta^{*}_{n}\hat{{S}}_{-}\hat{\rho})+dt\Gamma \hat{{S}}_{-}\hat{\rho}\hat{{S}}_{+}-p_{1}\hat{\rho}}{p_{1}}\right),\\
    &\nonumber=(1-d N)\left(\frac{\Gamma\hat{\mathcal{L}}[\hat{{S}}_{-}]\hat{\rho}\Delta t-\Delta t|\beta_{n}|^{2}\hat{\rho} +\Delta t\sqrt{\Gamma}\hat{\mathcal{H}}[\beta^{*}_{n}\hat{{S}}_{-}]\hat{\rho}-\Delta t\Gamma \hat{{S}}_{-}\hat{\rho}\hat{{S}}_{+}+\Delta t \Gamma \langle \hat{{S}}_{+}\hat{{S}}_{-}\rangle\hat{\rho}+|\beta_{n}|^{2}\Delta t\hat{\rho}}{1-p_{1}}\right)\\
    &\nonumber+d N\left(\frac{\Delta t|\beta_{n}|^{2}\hat{\rho} -\Delta t\sqrt{\Gamma}\hat{\mathcal{H}}[\beta^{*}_{n}\hat{{S}}_{-}]\hat{\rho}+\Delta t\Gamma \hat{{S}}_{-}\hat{\rho}\hat{{S}}_{+}-\Delta t \Gamma \langle \hat{{S}}_{+}\hat{{S}}_{-}\rangle\hat{\rho} -|\beta_{n}|^{2}\Delta t\hat{\rho}}{p_{1}}\right),\\
    &\nonumber=(1-d N)\left(\frac{\Gamma\hat{\mathcal{L}}[\hat{{S}}_{-}]\hat{\rho}\Delta t +\Delta t\sqrt{\Gamma}\hat{\mathcal{H}}[\beta^{*}_{n}\hat{{S}}_{-}]\hat{\rho}-\Delta t\Gamma \hat{{S}}_{-}\hat{\rho}\hat{{S}}_{+}+\Delta t \Gamma \langle \hat{{S}}_{+}\hat{{S}}_{-}\rangle\hat{\rho}}{1-p_{1}}\right)\\
    &\nonumber+ dN\left(\frac{ -\Delta t\sqrt{\Gamma}\hat{\mathcal{H}}[\beta^{*}_{n}\hat{{S}}_{-}]\hat{\rho}+\Delta t\Gamma \hat{{S}}_{-}\hat{\rho}\hat{{S}}_{+}-\Delta t \Gamma \langle \hat{{S}}_{+}\hat{{S}}_{-}\rangle\hat{\rho}}{p_{1}}\right),\\
    &\nonumber \approx \Gamma \hat{\mathcal{L}}[\hat{{S}}_{-}]\hat{\rho}\Delta t +\Delta t\sqrt{\Gamma}\hat{\mathcal{H}}[\beta^{*}_{n}\hat{{S}}_{-}]\hat{\rho}-\Delta t\Gamma \langle \hat{{S}}_{+}\hat{{S}}_{-}\rangle\hat{\mathcal{J}}[\hat{{S}}_{-}]\hat{\rho}-d N\left(\Gamma \hat{\mathcal{L}}[\hat{{S}}_{-}]\hat{\rho}\Delta t +\Delta t\sqrt{\Gamma}\mathcal{H}[\beta^{*}_{n}\hat{{S}}_{-}]\hat{\rho}-\Delta t\Gamma \langle \hat{{S}}_{+}\hat{{S}}_{-}\rangle\hat{\mathcal{J}}[\hat{{S}}_{-}]\hat{\rho}\right)\\
    &\nonumber + dN\left(\frac{ -\Delta t\sqrt{\Gamma}\hat{\mathcal{H}}[\beta^{*}_{n}\hat{{S}}_{-}]\hat{\rho}+\Delta t\Gamma \langle \hat{{S}}_{+}\hat{{S}}_{-}\rangle\hat{\mathcal{J}}[\hat{{S}}_{-}]\hat{\rho}}{p_{1}}\right),\\
    &\nonumber=\Gamma\hat{\mathcal{L}}[\hat{{S}}_{-}]\hat{\rho}\Delta t +\Delta t\sqrt{\Gamma}\hat{\mathcal{H}}[\beta^{*}_{n}\hat{{S}}_{-}]\hat{\rho}\left(1-dN -\frac{dN}{p_{1}}\right)+\Delta t\Gamma \langle \hat{{S}}_{+}\hat{{S}}_{-}\rangle\hat{\mathcal{J}}[\hat{{S}}_{-}]\hat{\rho}\left(dN +\frac{dN}{p_{1}}-1\right)- dN \Gamma \hat{D}[\hat{{S}}_{-}]\hat{\rho}\Delta t,\\
    &\nonumber=\Gamma\hat{\mathcal{L}}[\hat{{S}}_{-}]\hat{\rho}\Delta t +\Delta t\sqrt{\Gamma}\hat{\mathcal{H}}[\beta^{*}_{n}\hat{{S}}_{-}]\hat{\rho}\left(1-\frac{dN}{p_{1}}\right)+\Delta t\Gamma \langle \hat{{S}}_{+}\hat{{S}}_{-}\rangle\hat{\mathcal{J}}[\hat{{S}}_{-}]\hat{\rho}\left(\frac{dN}{p_{1}}-1\right),\\
    &\nonumber=\Gamma\hat{\mathcal{L}}[\hat{{S}}_{-}]\hat{\rho}\Delta t +\sqrt{\Gamma}\hat{\mathcal{H}}[\beta^{*}_{n}\hat{{S}}_{-}]\hat{\rho}\left(\Delta t-\frac{dN}{v_{c}}\right)+\Gamma \langle \hat{{S}}_{+}\hat{{S}}_{-}\rangle\hat{\mathcal{J}}[\hat{{S}}_{-}]\hat{\rho}\left(\frac{dN}{v_{c}}-\Delta t\right).
\end{align}
where we have introduced the operators $\hat{\mathcal{H}}[\hat{O}]\hat{\rho}=\hat{O}\hat{\rho}+\hat{\rho}\hat{O}^{\dagger}-\mathrm{tr}[(\hat{O}+\hat{O}^{\dagger})\hat{\rho}]\hat{\rho}$ with $\hat{O}=\beta^{*}_{n}\hat{{S}}_{-}$ and $\hat{\mathcal{J}}[\hat{Q}]\hat{\rho}=\frac{\hat{Q}\hat{\rho}\hat{Q}^{\dagger}}{\mathrm{tr}[\hat{Q}\hat{\rho}\hat{Q}^{\dagger}]}-\hat{\rho}$ with $\hat{Q}=\hat{{S}}_{-}$. The resulting stochastic equation takes the simple form
\begin{align}
    \Delta \hat{\rho}=\Gamma \hat{\mathcal{L}}[\hat{{S}}_{-}]\hat{\rho}\Delta t +\sqrt{\Gamma}\hat{\mathcal{H}}[\beta^{*}_{n}\hat{{S}}_{-}]\hat{\rho}\left(\Delta t-\frac{d N}{v_{c}}\right)+\Gamma \langle \hat{{S}}_{+}\hat{{S}}_{-}\rangle\hat{\mathcal{J}}[\hat{{S}}_{-}]\hat{\rho}\left(\frac{dN}{v_{c}}-\Delta t\right),
    \label{eq:app_stochastic}
\end{align}
with average of $dN$ satisfying $\mathbb{E}[dN]=\Delta t v_{c}$.

\subsection{Continuous Homodyne limit }
In the regimes $\Delta t \rightarrow 0$ and $|\beta_{n}|\rightarrow \infty$, we recover $v_{c}\rightarrow |\beta_{n}|^{2}$. Introducing the Wiener increment $dW=(v_{c}d t-dN)/|\beta_{n}|$, Eq.~\eqref{eq:app_stochastic} takes the form

\begin{align}
    \nonumber d \hat{\rho}&=\Gamma \hat{\mathcal{L}}[\hat{{S}}_{-}]\hat{\rho}dt +\sqrt{\Gamma}\hat{\mathcal{H}}[\me^{-\mi \varphi_{n}}\hat{{S}}_{-}]\hat{\rho}\frac{|\beta_{n}|^{2}}{v_{c}}dW-\Gamma \langle \hat{{S}}_{+}\hat{{S}}_{-}\rangle\hat{\mathcal{J}}[\hat{{S}}_{-}]\hat{\rho}\frac{|\beta_{n}|}{v_{c}}dW,\\
    &\simeq \Gamma \hat{\mathcal{L}}[\hat{{S}}_{-}]\hat{\rho}dt +\sqrt{\Gamma}\hat{\mathcal{H}}[\me^{-\mi \varphi_{n}}\hat{{S}}_{-}]\hat{\rho}dW.
    \label{eq:app_stochastic_2}
\end{align}
Note that the last term vanishes since it scales as $1/|\beta_{n}|$.  Eq.~\eqref{eq:app_stochastic_2} represents a general homodyne-like detection.

\begin{figure}[!h]
    \centering
    \includegraphics[width=0.43\linewidth]{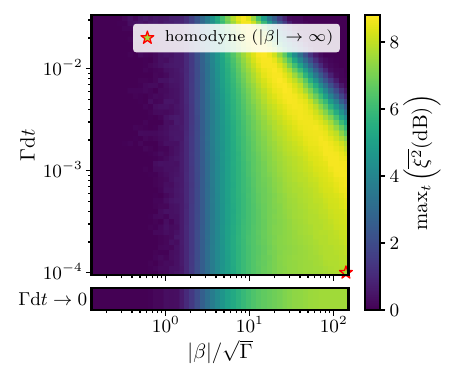}
    \caption{Maximum squeezing for $N=50$ and $n_T=1000$ for $\delta\phi=0$ for different values of $\mathrm{d}t$ and $\abs{\beta}=\abs{\alpha}/\sqrt{\mathrm{d}t}$. It is compared to the continuous limit $\mathrm{d}t\to 0$ and the homodyne limit $\abs{\beta}\to\infty,\mathrm{d}t\to 0,\abs{\alpha}\ll 1$. }
    \label{fig:2D_map}
\end{figure}

\section{Detection inefficiencies}

\begin{figure}
    \centering
    \includegraphics[width=\linewidth]{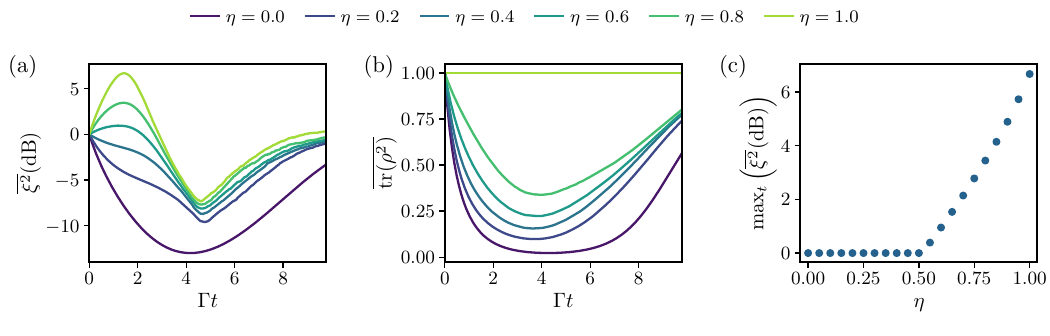}
    \caption{Adaptive photon counting with detection efficiency $\eta$ for $N=50$ initially fully excited atoms and $\delta\phi=0$. (a) Ensemble squeezing and (b) mean conditional purity versus time. (c) Peak ensemble squeezing versus detection efficiency. Each point uses $n_T=1000$ trajectories. Shaded bands and error bars show one Monte Carlo standard error, evaluated in (c) at the ensemble peak time.}
    \label{fig:inefficiencies}
\end{figure}

For the adaptive protocol in Fig.~\ref{fig:inefficiencies}, a photon incident on the detector after the local-oscillator displacement registers a click with probability $\eta$. The unnormalized conditional states for a click and for no click are, respectively,
\begin{align}
\tilde\rho_{\mathrm{click}} &= \eta \hat F_1\rho\hat F_1^\dagger, \\
\tilde\rho_{\mathrm{no\ click}} &= \hat F_0\rho\hat F_0^\dagger + (1-\eta)\hat F_1\rho\hat F_1^\dagger .
\end{align}
A bin without a registered click includes both the vacuum outcome and a missed photon. We sample the two records in proportion to their traces and normalize the corresponding state before updating the local-oscillator phase. On the sampled efficiency grid, squeezing first appears at $\eta=0.55$.

\begin{figure}
    \centering
    \includegraphics[width=0.7\linewidth]{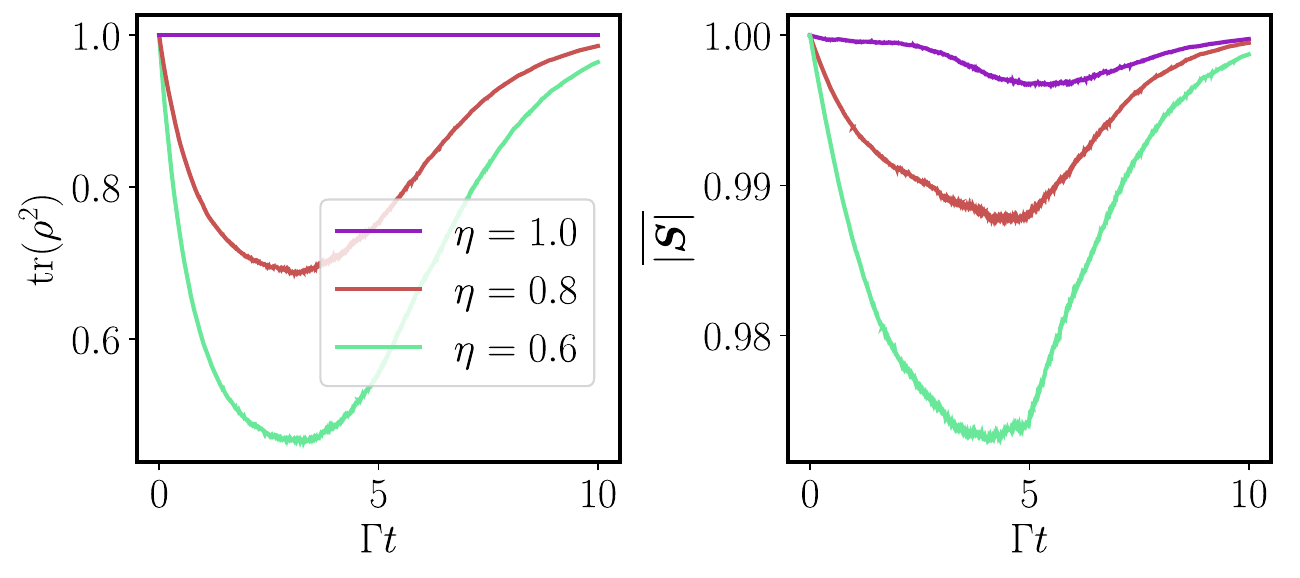}
    \caption{$N=50$, initial state $\ket{N}$, $n_{T}=100$ and periodic phases. The plot shows the robustness of the periodic protocol against detection inefficiencies.}
    \label{fig:periodic_efficiency}
\end{figure}

\section{Feedback timing and spontaneous emission.}

\begin{figure}[!t]
    \centering
    \includegraphics[width=0.9\linewidth]{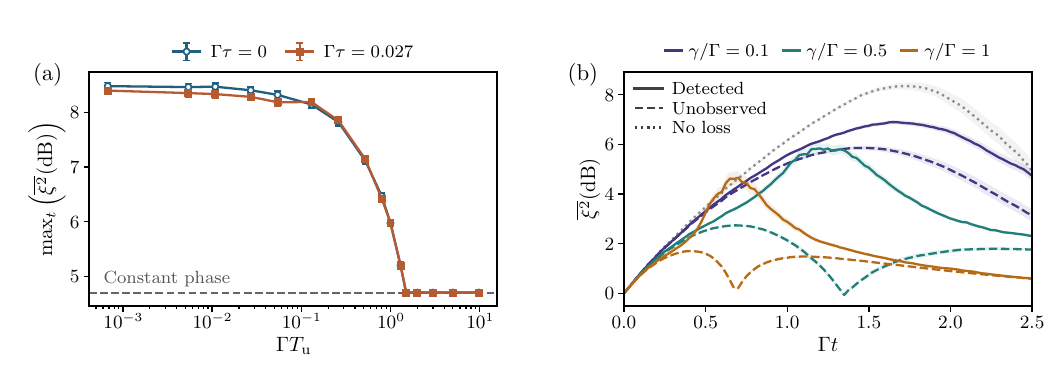}
    \caption{Feedback timing and spontaneous emission for $N=50$ atoms. (a) Peak ensemble squeezing versus the interval $T_u$ between local-oscillator phase updates for $\delta\phi=\pi/2$. The two curves correspond to feedback delays $\Gamma\tau=0$ and $0.027$. The dashed gray line shows the constant-phase result. Error bars denote one bootstrap standard error over $1000$ trajectories. (b) Ensemble-averaged spin squeezing $\overline{\xi^2}(\mathrm{dB})$ versus time for $\delta\phi=\pi$. Colors indicate the spontaneous-emission rate per atom, $\gamma/\Gamma=0.1$, $0.5$, or $1$. Solid curves show squeezing conditioned on detected spontaneous-emission events, and dashed curves show squeezing when these events are unobserved. The dotted gray curve shows the reference without spontaneous emission. Shaded bands denote one standard error of the ensemble mean over $100$ trajectories.}
    \label{fig:spont}
\end{figure}

The local-oscillator phase can be updated at a finite rate $1/T_u$, and the feedback loop can introduce a delay $\tau$. The detector continues to record photons in every bin. At each update time $t$, the phase is set using the record through $t-\tau$ and held fixed until the next update. Figure~\ref{fig:spont}(a) shows that for $\Gamma T_u=0.054$ and $\Gamma\tau=0.027$, the peak ensemble squeezing is reduced by only $0.3$~dB relative to updating after every bin without delay.

Each atom undergoes independent spontaneous emission at rate $\gamma$. We monitor the collective output in both cases considered in Fig.~\ref{fig:spont}(b). In one case we also record each spontaneous-emission event without resolving which atom emitted the photon; in the other we average over these unobserved events. The squeezing curves initially follow the reference with $\gamma=0$ and separate as $\gamma t$ increases. At $\gamma/\Gamma=0.1$, spontaneous emission accelerates the decay of the excited population. With unobserved emission the squeezing peaks earlier, at $\Gamma t\simeq1.47$ instead of $1.75$, and reaches $5.9$~dB compared with $8.3$~dB in the reference. Recording the events preserves more of the squeezing, with a peak of $6.9$~dB at $\Gamma t\simeq1.65$. At $\gamma/\Gamma=1$, the peak falls to $4.7$~dB with the emission record and to only $1.7$~dB without it.

\section{Optimization of $\mathrm{d}t$ and $\abs{\beta}$}

\begin{figure}[h!]
    \centering
    \includegraphics[width=\linewidth]{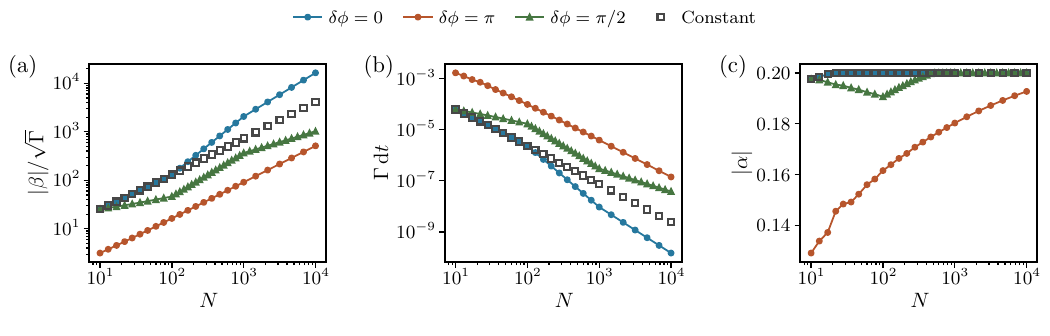}
    \caption{Kraus measurement settings used in Fig.~\ref{fig:2}(d). (a) Local-oscillator amplitude $\abs{\beta}/\sqrt{\Gamma}$, (b) bin duration $\Gamma\Delta t$, and (c) displacement per bin $\abs{\alpha_n}=\abs{\beta}\sqrt{\Delta t}$. For each adaptive phase offset, we selected the local-oscillator strength in pilot scans at representative atom numbers and interpolated between those sizes. Open squares show the prescribed settings for the constant-phase protocol.}
    \label{fig:optimization}
\end{figure}

\begin{figure}
    \centering
    \includegraphics[width=\linewidth]{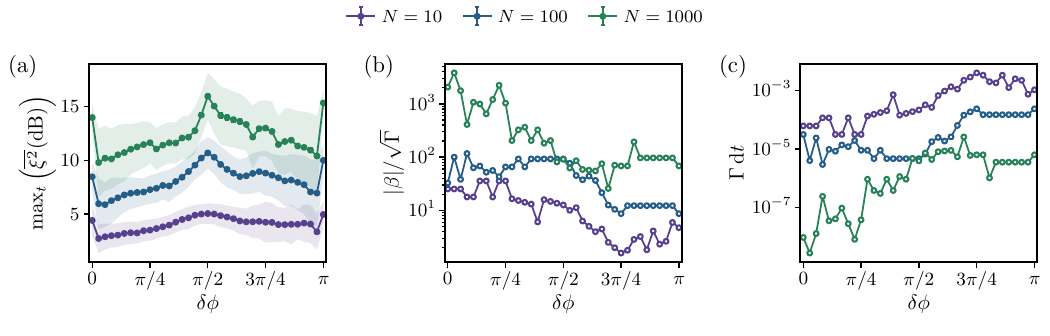}
    \caption{Pilot-optimized Kraus measurement settings for the angular steering scan in Fig.~\ref{fig:control}. (a) Peak ensemble squeezing for $N=10,100,1000$. At each phase offset $\delta\phi$, we average $\xi^2(t)$ over 1000 trajectories and report the maximum of the resulting squeezing curve in dB. Bands show one standard deviation of the trajectory squeezing in dB at the ensemble peak time. Error bars show one Monte Carlo standard error. (b,c) Local-oscillator amplitude $\abs{\beta}/\sqrt{\Gamma}$ and bin duration $\Gamma\Delta t$. For each $N$ and $\delta\phi$, pilot scans selected the local-oscillator strength, and the bin duration was chosen to satisfy the weak-bin bound. The resulting displacement $\abs{\alpha_n}=\abs{\beta}\sqrt{\Delta t}$ ranges from $0.10$ to $0.20$.}
    \label{fig:angular_optimization}
\end{figure}

\section{Connection between constant local oscillator phase and the atomic azimuthal phase}
Le us consider the initial quantum state $\ket{N}$ and the Kraus operators with constant phase $\varphi_{n}=\varphi\ \forall n$.
\begin{align}
&\hat{{F}}_{0_{n}}=\hat{{M}}_{0}-|\alpha|f(\varphi)\hat{{M}}_{1},\\
&\hat{{F}}_{1_{n}}= f(\varphi)\hat{{M}}_{1}+|\alpha|\hat{{M}}_{0}.
\end{align}
where $f(\varphi)=\me^{-\mi(\varphi + \pi/2)}$. For a Dicke state $\ket{m}$, we obtain $\hat{M}_{0}\ket{m}=(1-\frac{1}{2}\Delta t\gamma h^{2}_{m})\ket{m}$ and $\hat{M}_{1}\ket{m}=-\sqrt{\Delta t \gamma }h_{m}\ket{m-1}$. 

In the limit $\Delta t \rightarrow 0$, the Kraus operators commute $[\hat{F}_{0_{n}},\hat{F}_{1_{n}}]\sim (\Delta t)^{3/2}\rightarrow 0$. After $z$-steps, we consider that $\hat{F}_{0}$ is applied $a$-times and $\hat{F}_{1}$ $b$-times such that $a+b=z$. The evolved state takes the form:

\begin{align} \ket{\Psi_{a+b}}\sim\left(\prod_{p=1}^{b}\hat{F}_{1}\right)\left(\prod_{q=1}^{a}\hat{F}_{0}\right)\ket{N}.
\end{align}
Using a binomial expansion of commuting operators
\begin{align}
&\left(\prod_{q=1}^{a}\hat{F}_{0}\right)=\sum_{r=0}^{a}{{a \choose r}}(-|\alpha|f(\varphi))^{r}\hat{M}^{a-r}_{0}\hat{M}^{r}_{1},\\
&\left(\prod_{p=1}^{b}\hat{F}_{1}\right)=\sum_{s=0}^{b}{{b \choose s}}|\alpha|^{b-s}f(\varphi)^{s}\hat{M}^{b-s}_{0}\hat{M}^{s}_{1},\\
&\left(\prod_{p=1}^{b}\hat{F}_{1}\right)\left(\prod_{q=1}^{a}\hat{F}_{0}\right)=\sum_{r=0}^{a}\sum_{s=0}^{b}{{b \choose s}}{{a \choose r}}(-|\alpha|)^{b+r-s}f(\varphi)^{r+s}\hat{M}^{a+b-r-s}_{0}\hat{M}^{r+s}_{1}.
\end{align}
we define $j=r+s$ and then $0 \leq r \leq a$ and $j-b\leq r\leq j$. Thus $\mathrm{max}(0,j-b)\leq r \leq \mathrm{min}(a,j)$ and $0\leq j \leq a+b$
\begin{align}
\nonumber\left(\prod_{p=1}^{b}\hat{F}_{1}\right)\left(\prod_{q=1}^{a}\hat{F}_{0}\right)&=\sum_{j=0}^{a+b}f(\varphi)^{j}\left[\sum_{r=\mathrm{max}(0,j-b)}^{\mathrm{min}(a,j)}{{b \choose j-r}}{{a \choose r}}(-|\alpha|^{b+2r-j})\right]\hat{M}^{a+b-j}_{0}\hat{M}^{j}_{1},\\
&=\sum_{j=0}^{a+b}f(\varphi)^{j}k^{(a,b)}_{j}\hat{M}^{a+b-j}_{0}\hat{M}^{j}_{1}.
\end{align}
where $k^{(a,b)}_{j}=\sum_{r=\mathrm{max}(0,j-b)}^{\mathrm{min}(a,j)}{{b \choose j-r}}{{a \choose r}}(-|\alpha|^{b+2r-j})$. We compute now

\begin{align}
    &\hat{M}^{j}_{1}\ket{N}=(-\sqrt{\Delta t \gamma})^{j}\left[\prod_{x=1}^{j}h_{N-x-1}\right]\ket{N-j},\\
    &\hat{M}^{a+b-j}_{0}\hat{M}^{j}_{1}\ket{N}=(-\sqrt{\Delta t \gamma})^{j}\left[\prod_{x=1}^{j}h_{N-x-1}\right]\left(1-\frac{\gamma \Delta t}{2}h^{2}_{N-j}\right)^{a+b-j}\ket{N-j}.
\end{align}
Introducing $c^{(a,b)}_{j}=k^{(a,b)}_{j}(-\sqrt{\Delta t \gamma})^{j}\left[\prod_{x=1}^{j}h_{N-x-1}\right]\left(1-\frac{\gamma \Delta t}{2}h^{2}_{N-j}\right)^{a+b-j}$, the final unnormalized state takes the form

\begin{align}
    \ket{\Psi_{a+b}}\sim \sum_{j=0}^{\mathrm{min}(a+b,N)}f(\varphi)^{j}c^{(a,b)}_{j}\ket{N-j}.
\end{align}

Note that $\hat{S}_{-}\ket{\Psi_{a+b}}=\sum_{j=0}^{\mathrm{min}(a+b,N)}f(\varphi)^{j}c^{(a,b)}_{j}h_{N-j}\ket{N-j-1}$. Thus 

\begin{align}
    \nonumber\langle \hat{S}_{-} \rangle &\sim \sum_{l=0}^{\mathrm{min}(a+b,N)}\sum_{j=0}^{\mathrm{min}(a+b,N)}(f(\varphi)^{*})^{l}c^{(a,b)}_{l}h_{N-l}f(\varphi)^{j}c^{(a,b)}_{j}h_{N-j}\delta_{N-l,N-j-1},\\
    &=\sum_{j=0}^{\mathrm{min}(a+b,N)}(f(\varphi)^{*})^{j+1}f(\varphi)^{j}c^{(a,b)}_{j+1}c^{(a,b)}_{j}h_{N-j-1}h_{N-j}.
\end{align}

From the last expression we obtain  $\mathrm{arg}(\langle \hat{S}_{-}\rangle)=\mathrm{arg}(f(\varphi)^{*})\ \ (\mathrm{mod}\ \pi)=\varphi+\pi/2\ \ (\mathrm{mod}\ \pi)$. The $(\mathrm{mod}\ \pi)$ appears because the sign of $c^{(a,b)}_{j+1}c^{(a,b)}_{j}$ is unknown.

\section{Spin squeezing parameter for Dicke states}
The family of Dicke states $\{\ket{m}\}_{m=0}^{N}$ satisfies $\langle \hat{S}_{x}\rangle=\langle \hat{S}_{y}\rangle=0$, then the mean spin direction  lives along the $\vec{z}$ axis of the collective Bloch sphere. This implies that the minimization for spin squeezing can be performed on the $\vec{x}$-$\vec{y}$ plane. Using $\hat{S}_{-}\ket{m}=h_{m}\ket{m-1}$ and $\hat{S}_{+}\ket{m}=h_{m+1}\ket{m+1}$ with $h_{m}=\sqrt{m(N-m+1)}$, we obtain:
\begin{align}
    &\bra{m} \hat{S}^{2}_{x}\ket{m}=\bra{m} \hat{S}^{2}_{y}\ket{m}=\frac{1}{4}(h^{2}_{m+1}+h^{2}_{m}),\\
&\bra{m}\hat{S}_{x}\hat{S}_{y}\ket{m}=\frac{1}{4\mi}(h^{2}_{m+1}-h^{2}_{m}).
\end{align}
taking $\vec{n}_{\perp}=(\cos{\delta},\sin{\delta},0)$, we get $\bra{m} \hat{S}^{2}_{\vec{n}_{\perp}}\ket{m}=\frac{1}{4}(h^{2}_{m+1}+h^{2}_{m})$. Now the spin squeezing parameter reads $\xi^{2}=\frac{(h^{2}_{m+1}+h^{2}_{m})}{N}=\frac{2mN+N-2m^{2}}{N}\geq 1$.

\section{Density matrix spin squeezing,  purity and spin length}
\begin{figure}[h!]
    \centering
    \includegraphics[width=0.7\linewidth]{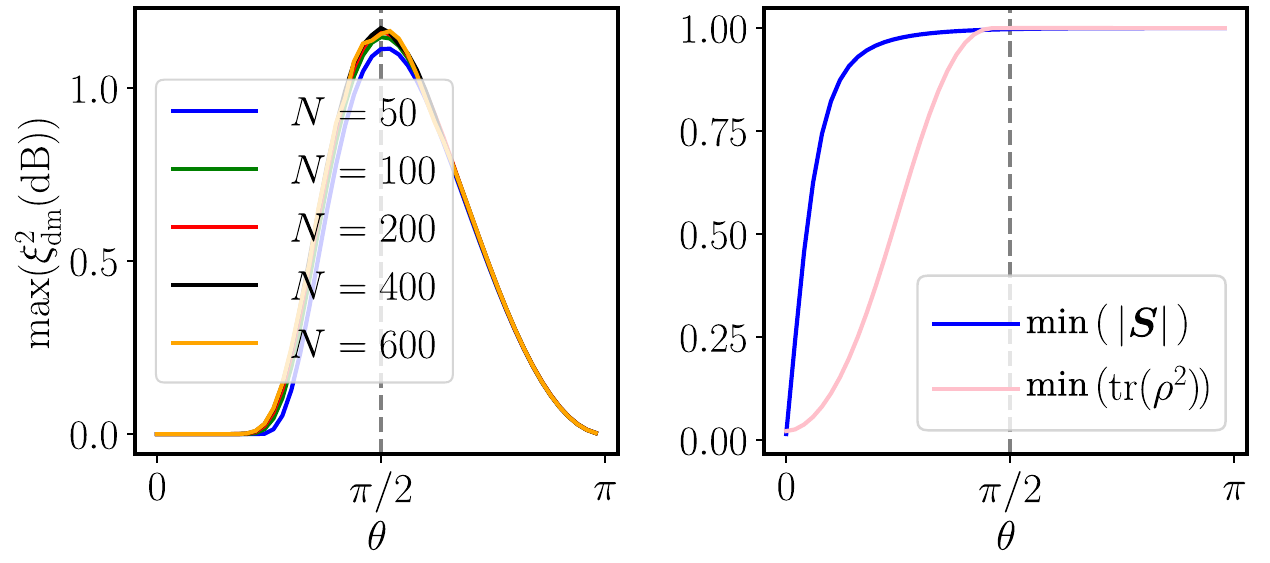}
    \caption{Left: At the density matrix level, spin squeezing does not scale. It saturates around $\mathrm{max}(\xi^{2}_{\mathrm{dm}}(\mathrm{dB}))\approx 1.17$ for $\theta \approx \pi/2$. Right: For quantum states below the equator, the collective decay channel $\hat{S}_{-}$ keeps the evolution density matrix close to the collective Bloch sphere surface.}
    \label{fig:xi_density}
\end{figure}

At the density matrix level, quantum entanglement is generated when $\theta\in(0,\pi)$. In particular, the strongest spin squeezing occurs when $\theta\approx \pi/2$ and it does not scale with the number of particles as exemplified in Fig.~\ref{fig:xi_density}.

As found in the main text (Fig. \ref{fig:2}), at the trajectory level, quantities such as: spin length, entanglement entropy and spin squeezing have a similar behavior after the equator $(\theta >\pi/2)$. We attribute it to the fact that in this interval, the density matrix itself remains close to the surface and pure under collective decay. We show this in the right panel of  Fig.~\ref{fig:xi_density}, where for each initial state $\theta$, we evolve the dynamics until the steady state and take the minimum spin length and purity achieved during the evolution for $N=100$. 

\end{document}